%% file: main.tex
\documentclass[conference,compsoc]{IEEEtran}
\usepackage[utf8]{inputenc} 
\usepackage[T1]{fontenc}    
\usepackage{hyperref}       
\usepackage{url}            
\usepackage{booktabs}       
\usepackage{amsfonts}       
\usepackage{nicefrac}       
\usepackage{microtype}      
\usepackage{xcolor}         
\usepackage{graphicx}
\usepackage{enumerate}
\usepackage{amsmath}
\usepackage{enumitem}
\usepackage{comment}

\ifCLASSOPTIONcompsoc
  \usepackage[nocompress]{cite}
\else
  \usepackage{cite}
\fi
\ifCLASSINFOpdf
\else
\fi

\newcommand{\sysname}{TrustDistill}
\newcommand{\sysnameatt}{TrustDistill-Attack}
\newcommand{\sysnamedef}{TrustDistill-Guard}

\begin{document}
%
\title{When Logits Lie: Attacking and Defending Federated LLM Distillation}

\author{\IEEEauthorblockN{Sahar Ghoflsaz Ghinani, Elaheh Sadredini}
\IEEEauthorblockA{University of California, Riverside\\
\{sghof001, elahehs\}@ucr.edu}}
\maketitle

\begin{abstract}
Federated distillation (FD) enables language models to collaborate by transferring knowledge without exchanging model parameters or private data. This supports heterogeneous federated learning while reducing communication overhead. However, this approach introduces a new attack surface: malicious clients can manipulate the logits they send to the server to promote an attacker-targeted token prediction. These poisoned submissions can remain statistically similar to benign submissions while altering the transferred knowledge, limiting the effectiveness of aggregation rules that rely on outlier detection.

In this paper, we introduce \sysnameatt{}, a client-side logit poisoning attack that promotes attacker-targeted predictions while maintaining statistical similarity to benign submissions. To counter this threat, we propose \sysnamedef{}, a two-stage server-side defense that combines lightweight statistical screening with an LLM-based semantic consistency check to detect poisoned submissions that evade numerical outlier detection. The defense supports heterogeneous client models without accessing their private data or model parameters. We evaluate \sysnameatt{} and \sysnamedef{} in a heterogeneous FedMKT setting with a LLaMA-2-7B model on the server and several small language models (SLMs) on the client side. Our experiments show that \sysnameatt{} evades cosine-based screening while maintaining model accuracy close to the attack-free baseline. Under attack, \sysnamedef{} achieves higher final accuracy than cosine-only screening while reducing final training loss toward the attack-free baseline, highlighting the benefit of incorporating semantic consistency.

\end{abstract}


%
\IEEEpeerreviewmaketitle

\input{Introduction}
\input{background}

\input{Implementation}

\input{Evaluation}

\input{conclusion}

\bibliographystyle{IEEEtran}
\bibliography{references}

\end{document}

%% file: Introduction.tex
\section{Introduction}

Federated learning (FL) enables multiple clients to train a shared global model without directly sharing their raw private data with a central server~\cite{bonawitz2019federatedlearningscaledesign,mcmahan2023communicationefficientlearningdeepnetworks,10.1145/3133956.3133982,McMahan2017,mcmahan2018,prio}. In traditional parameter-based FL, clients train local models on private data and transmit model parameters or gradients for server-side aggregation. Extending this approach to large language models (LLMs), however, creates substantial communication and deployment challenges~\cite{communication,fedmkt,Wu_2022}. Exchanging LLM parameters or gradients can be costly, while standard parameter averaging requires compatible model structures, limiting collaboration among clients with different computational and storage capabilities~\cite{yu2024logitpoisoningattackdistillationbased,fatellm,fedmkt,li2019fedmdheterogenousfederatedlearning}. Avoiding raw-data exchange also does not eliminate privacy concerns: shared gradients or parameters can expose information about private training data, motivating extensive work on leakage risks and privacy-preserving aggregation~\cite{leak1,10.1145/3133956.3133982,rofl,elsa,gargary2024systematicreviewfederatedgenerative}. Moreover, model weights may themselves represent intellectual property that participants are unwilling to disclose~\cite{fusefl,li2019fedmdheterogenousfederatedlearning}.

Knowledge distillation (KD)-based federated learning, also known as federated distillation (FD), offers an alternative interface for collaboration~\cite{yu2024logitpoisoningattackdistillationbased,fedmkt,11072238,11195054,Wu_2022,li2019fedmdheterogenousfederatedlearning}. Instead of exchanging model parameters, clients share predictions, typically logits or soft labels, on a shared public dataset. The server aggregates or selectively uses these predictions as supervision for training the global model through KD. In some federated LLM frameworks such as FedMKT~\cite{fedmkt}, knowledge transfer is bidirectional: client-side small language models (SLMs) contribute knowledge to a server-side LLM, which in turn transfers knowledge back to the clients.

This prediction-based interface offers three practical advantages. First, exchanging outputs can reduce communication overhead relative to transmitting model parameters, although the savings depend on the public dataset size, sequence lengths, and number of transmitted logits~\cite{yu2024logitpoisoningattackdistillationbased,Wu_2022}. Second, participants retain their model weights locally while sharing the tokenizer information required for heterogeneous knowledge transfer~\cite{fedmkt,li2019fedmdheterogenousfederatedlearning}. Third, FD accommodates models with different architectures and private data distributions, enabling resource-constrained clients to collaborate with a larger server model~\cite{yu2024logitpoisoningattackdistillationbased,fatellm,fedmkt,li2019fedmdheterogenousfederatedlearning}. These properties make FD attractive for federated LLM training, but they also make the integrity of exchanged predictions a security concern.

\textbf{The security boundary shifts from model updates to training supervision.} In FD, client-submitted logits are inputs to the global model's learning process. A malicious client can therefore influence that process without directly accessing or modifying the server's parameters. Poisoning can occur through manipulated local training or through direct alteration of outgoing logits~\cite{yu2024logitpoisoningattackdistillationbased,tang2024logitspoisoningfederateddistillation}. The latter is particularly consequential: a compromised client can follow the normal local training procedure, retain its unmodified local model, and submit a poisoned copy of its predictions. Once admitted to distillation, those predictions become adversarial supervision. The server must therefore decide which client knowledge to trust from submissions whose numerical plausibility need not reflect their correctness.

Recent studies establish that logit poisoning can disrupt federated distillation, including through malicious class-level predictions designed to remain statistically similar to benign submissions~\cite{yu2024logitpoisoningattackdistillationbased,tang2024peakcontrolledlogits,11072238}. Heterogeneous federated LLM distillation presents a distinct setting for this threat. Conventional classification-based FD exchanges predictions over a common set of classes\cite{tang2024peakcontrolledlogits,yu2024logitpoisoningattackdistillationbased,11195054,li2019fedmdheterogenousfederatedlearning,tang2024logitspoisoningfederateddistillation}. Language models, in contrast, may use different tokenizers and vocabularies, and frameworks such as FedMKT transmit sparse top-$k$ next-token logits rather than full-vocabulary distributions. Before comparing submissions or using them for knowledge transfer, the server must align their token representations~\cite{fedmkt}. Sparsity and alignment introduce additional variation into numerical comparisons, complicating the distinction between poisoning and legitimate differences among clients.

\textbf{The first challenge is that numerical similarity does not establish semantic correctness.} Similarity-based defenses identify suspicious submissions through deviations from an estimated benign reference. Yet an attacker can manipulate selected predictions while retaining high overall similarity to benign outputs~\cite{11072238,cai2025graphrepresentationbasedmodelpoisoning}. At the token level, changing the relative ranking of a few competing candidates can change the predicted answer without a large change in the surrounding distribution. A poisoned submission can therefore resemble benign knowledge numerically while conveying incorrect supervision. Detecting this behavior requires examining what the submitted predictions mean in the context of the task.

Client heterogeneity makes this distinction difficult in both directions. Benign predictions vary with model architecture, tokenization, training data, and model capability, so numerical disagreement alone is insufficient evidence of poisoning. Conversely, numerical agreement does not make a prediction correct. Semantic analysis must also account for the representation actually available to the server: reconstructing answer fragments from sparse next-token logits can produce incomplete words, missing tokens, and grammatical errors. A verifier must distinguish these reconstruction artifacts from substitutions that change the answer's meaning. Although LLM-based poisoning detection has been explored for parameter-based FL using statistical and behavioral features of client model updates~\cite{11195054}, our focus is the semantic consistency of the sparse token predictions exchanged in heterogeneous federated LLM distillation, without inspecting client model parameters.

\textbf{The second challenge is that clients may influence both the supervision and its selection.} Knowledge-transfer protocols can use reported quality metrics to decide which predictions teach the server model. FedMKT, for example, employs a loss-based selection mechanism~\cite{fedmkt}. A malicious client can manipulate its submitted logits and report an artificially low cross-entropy loss, increasing the likelihood that its poisoned predictions are selected. Statistical evasion and selection manipulation thus serve complementary purposes: one helps a poisoned submission survive screening, while the other helps it become influential supervision. Securing this interface requires considering the integrity of both prediction content and client-reported selection metadata.

We introduce \textbf{\sysnameatt{}}, a client-side logit poisoning attack that targets this interface in heterogeneous federated LLM distillation. The attack manipulates outgoing top-$k$ logits to promote attacker-chosen incorrect tokens while constraining cosine-similarity deviations from benign predictions. It constructs its reference from the malicious client's own logits and previously received global LLM predictions, using information available through normal participation in the protocol. It requires neither access to other clients' submissions nor access to the server's model parameters. When teacher selection depends on client-reported losses, the attack also falsifies those losses to favor selection of its poisoned submissions. By manipulating outgoing knowledge rather than local training, \sysnameatt{} aims to corrupt server-side distillation and degrade global-model performance while evading similarity-based screening.

We propose \textbf{\sysnamedef{}}, a two-stage server-side defense that checks both the numerical structure and the semantic content of submitted knowledge before distillation. After aligning client-submitted logits, the first stage applies cosine similarity-based clustering to identify statistical outliers. The second stage uses an LLM-based semantic verifier to examine answer fragments reconstructed from the surviving submissions in the context of the original questions and available ground-truth answers. The verifier is instructed to tolerate reconstruction noise while identifying meaningful changes in answer content. Only submissions that pass both stages remain eligible for server-side knowledge transfer. The defense thereby adds task-grounded evidence to statistical screening without accessing client weights or private data. Its semantic checks use the reference answers available in our public-data setting; numerical agreement alone is not treated as evidence that supervision is correct.

We evaluate \sysnameatt{} and \sysnamedef{} in a heterogeneous FedMKT setting using ARC-E, ARC-C, RTE, and WIC. The attack maintains sufficient statistical similarity to evade cosine-based screening while degrading the knowledge transferred to the server. On ARC-E, it reduces global LLM accuracy by approximately eight percentage points, from 74\% to 66\%; cosine-only screening provides little improvement. \sysnamedef{} recovers approximately eight percentage points, restoring accuracy to a level comparable to the attack-free baseline. The selected defense configuration achieves an observed false negative rate of 0\% across the three evaluated datasets. This detection result has a cost: on ARC-E and ARC-C, the corresponding false positive rates are 33.0\% and 37.0\%, respectively. We therefore evaluate detection together with retained model utility, rather than treating rejection of malicious submissions alone as sufficient evidence of effectiveness. The attack introduces 8.1\%--24.8\% client-side computational overhead across the measured workloads, while the defense adds no more than 10.0\% server-side overhead on all datasets. The semantic verifier accounts for less than 35\% of this additional defense overhead.

\textbf{Our key contributions are:}
\begin{itemize}

    \item \textbf{An attack on the integrity of selective knowledge transfer.} We introduce \sysnameatt{}, a client-side attack for heterogeneous federated LLM distillation that combines similarity-constrained poisoning of outgoing token logits with manipulation of reported selection losses. The attack promotes attacker-chosen incorrect tokens without requiring access to other clients' submissions or the server's model parameters.

    \item \textbf{A defense combining statistical and semantic evidence.} We propose \sysnamedef{}, a two-stage server-side defense that combines cosine similarity-based outlier screening with LLM-based verification of reconstructed client predictions. The verifier uses public task context and available reference answers to identify semantic inconsistencies that numerical similarity can conceal, while accounting for reconstruction noise.

    \item \textbf{An evaluation of attack impact, defense effectiveness, and cost.} We evaluate the attack and defense in a heterogeneous FedMKT setting across four datasets. Our analysis measures global LLM accuracy (\S\ref{subsec:performance}), detection errors (\S\ref{subsec:detection_performance}) including false positives , client-side KD behavior (\S\ref{subsec:performance}), and computational overhead (\S\ref{subsec:computational_overhead}), exposing the tradeoff between rejecting poisoned supervision and retaining benign knowledge.

    \item \textbf{Artifacts for reproducible security evaluation.} We will publicly release the implementations of \sysnameatt{} and \sysnamedef{}, experimental configurations, and evaluation scripts to support reproducibility and further research on the privacy and integrity of federated LLM distillation.

\end{itemize}

%% file: background.tex
\section{Related Work}
\label{sec:relatedwork}

\subsection{Knowledge Distillation for Heterogeneous FedLLMs}
\label{subsec:kdfedllm}

Knowledge distillation enables a student model to learn from a teacher using the teacher's predictions. This provides a foundation for transferring knowledge across different model architectures~\cite{hinton2015distillingknowledgeneuralnetwork}. For generative language models, MiniLLM adopts reverse KL divergence to improve knowledge transfer from teacher models to smaller students~\cite{gu2024minillm}.
FuseLLM combines knowledge from multiple heterogeneous LLMs through their output distributions~\cite{wan2024knowledgefusionlargelanguage}.
ProFuser further investigates the selection of advantageous teacher models by combining cross-entropy values during training with the evaluation of generated inference outputs~\cite{shi2025profuserprogressivefusionlarge}.
These studies highlight the importance of both distillation objectives and the teacher knowledge selection process.

KD also supports federated collaboration among heterogeneous models. FedMD enables participants with different model architectures to exchange knowledge through predictions on public data~\cite{li2019fedmdheterogenousfederatedlearning}.
FedGEMS selectively combines client knowledge and server knowledge to train a server model. This larger model then transfers knowledge back to clients~\cite{cheng2021fedgemsfederatedlearninglarger}.
Fed-ET similarly trains a server model using the ensemble knowledge of smaller, heterogeneous client models~\cite{ijcai2022p399}.
FedKD combines mutual distillation with dynamic gradient compression to reduce communication costs~\cite{Wu_2022}.

FedMKT specifically addresses mutual knowledge transfer between a server-side LLM and client-side SLMs~\cite{fedmkt}. It aligns heterogeneous tokenizations using minimum edit distance (MinED) and employs DualMinCE to select useful supervision from exchanged loss--logit pairs. After receiving the clients' submissions, the server selects the client prediction with the lowest reported cross-entropy loss if that loss is lower than the server's own loss.
Thus, both the submitted predictions and their associated loss values influence knowledge selection. This selective knowledge-transfer interface introduces an attack surface that motivates \sysnameatt{}, the attack proposed in this paper, and \sysnamedef{}, a defense system that aims to protect such settings.

\subsection{Poisoning Attacks on Federated Distillation}
\label{subsec:poisoning}

Poisoning attacks on federated learning have shown that malicious submissions do not need to appear as extreme statistical outliers to affect model training. Baruch et al. demonstrate how small adversarial perturbations can subvert distributed learning~\cite{NEURIPS2019_ec1c5914}.
Fang et al. formulate local model poisoning attacks against Byzantine-robust aggregation rules~\cite{247652}. Although these attacks target parameter- or gradient-based collaboration, they demonstrate that statistically plausible submissions can still influence global model training.

In federated distillation, instead of parameters or gradients, the exchanged predictions or logits become the poisoning target. Yu et al. manipulate client logits through shuffling and scaling to disrupt predictions and confidence values~\cite{yu2024logitpoisoningattackdistillationbased}. FDLA manipulates transmitted logits to poison knowledge transfer and degrade client model performance~\cite{tang2024logitspoisoningfederateddistillation}.
PCFDLA modifies FDLA by controlling logit peak values to construct stealthy poisoned submissions~\cite{tang2024peakcontrolledlogits}.
ManipulatingKD formulates similarity-constrained logit poisoning against robust aggregation, allowing malicious predictions to remain statistically similar to benign submissions while corrupting transferred knowledge~\cite{11072238}. These studies demonstrate that numerical similarity does not necessarily guarantee the integrity of knowledge exchanged through federated distillation.

Previous works mainly target models with a fixed number of output classes or parameter-based FL, while \sysnameatt{} targets selective knowledge transfer between heterogeneous language models that exchange sparse token-level predictions. The attack manipulates submitted logits to promote attacker-selected incorrect tokens while maintaining statistical similarity to benign predictions. Furthermore, it exploits the loss-based knowledge-selection mechanism by manipulating client-reported losses to increase the likelihood that poisoned predictions are selected for distillation.

\subsection{Defenses Against Poisoning in FD}

Robust aggregation is widely used to mitigate malicious submissions in federated learning. Krum selects updates based on distance relationships~\cite{NIPS2017_f4b9ec30}, while coordinate-wise median and trimmed-mean methods provide robustness guarantees under specific assumptions~\cite{pmlr-v80-yin18a}.
However, these methods primarily target parameter or gradient aggregation, whereas federated distillation requires examining the predictions used for knowledge transfer.

Several approaches address robustness in KD-based federated learning. Cronus combines black-box knowledge transfer with robust aggregation~\cite{chang2019cronusrobustheterogeneouscollaborative}.
FedGEMS employs selective knowledge fusion and evaluates its robustness against poisoning attacks~\cite{cheng2021fedgemsfederatedlearninglarger}.
Yu et al. use spectral clustering to estimate benign reference logits and assign aggregation weights according to cosine similarity~\cite{yu2024logitpoisoningattackdistillationbased}.
Ma et al. combine entropy-based screening with cosine-distance analysis to identify anomalous logit submissions~\cite{robust}.
These approaches primarily rely on statistical properties of exchanged predictions. In addition, they mostly target CNNs or tasks with a fixed number of output classes. Similarity-constrained attacks such as ManipulatingKD demonstrate that malicious logits may evade numerical outlier detection systems~\cite{11072238}.

LLM-assisted poisoning detection provides a complementary direction. DistilGuard transforms statistical and behavioral features of client model updates into natural-language representations and employs a fine-tuned LLM to identify malicious submissions~\cite{11195054}. Unlike DistilGuard, which analyzes features of client model updates, \sysnamedef{} examines the semantic consistency of predictions exchanged during heterogeneous federated LLM distillation.

In particular, reconstructing textual answers from sparse token-level logits may introduce incomplete words, subword artifacts, and grammatical inconsistencies that do not necessarily indicate poisoning. \sysnamedef{} addresses this challenge through semantic consistency checking, which evaluates the meaning conveyed by the submitted logits rather than relying solely on numerical similarity or exact textual agreement.
\sysnamedef{} combines lightweight statistical screening with LLM-based semantic verification before client submissions enter the selective knowledge-transfer process. This enables the server to examine submissions for meaningful semantic deviations without accessing clients' private data or model parameters.

%% file: Implementation.tex
\section{\sysname{} Scheme}

\subsection{Overview and Threat Model}
\label{subsec:overview_threat}

\begin{figure}[htp]
\centerline{\includegraphics[width=3in, trim={0cm 0cm 0cm 0cm}]{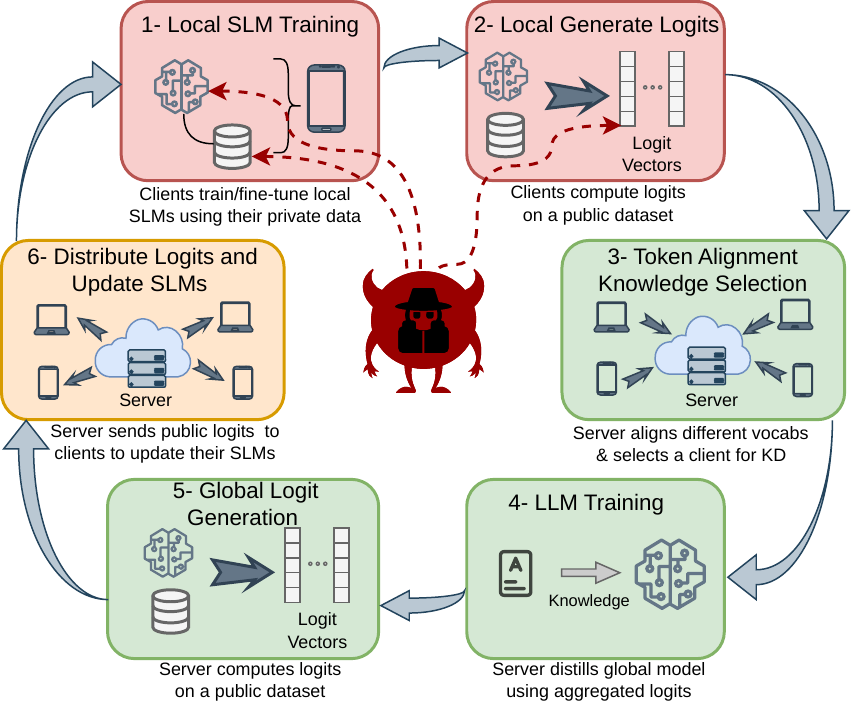}}
\caption{Federated mutual knowledge transfer and its client-submission attack surface.}
\label{fig:baseline}
\end{figure}

We consider the federated mutual knowledge transfer setting (FedMKT)~\cite{fedmkt}, as illustrated in Fig.~\ref{fig:baseline}. In this setting, $n$ heterogeneous clients collaboratively improve a global LLM through knowledge distillation (KD). Each client $i \in \{1, 2, \dots, n\}$ holds a local small language model ($\mathrm{SLM}_i$) and a private training dataset $\mathcal{D}_i$. 
All participants have access to a shared public dataset $\mathcal{D}_{\mathrm{pub}}$, which includes ground-truth answers and is used for knowledge transfer between the SLMs and the LLM.
 As shown in Fig.~\ref{fig:baseline}, the workflow proceeds as follows:

\begin{enumerate}[nosep,leftmargin=*,start=1]

    \item \textbf{Local SLM Training:}
    In each training round, clients fine-tune their local SLMs using private data.

    \item \textbf{Local Logit Generation:}
    Clients then evaluate their local SLMs on $\mathcal{D}_{\mathrm{pub}}$ and compute token-level logits for each public example $x_b \in \mathcal{D}_{\mathrm{pub}}$:
    \begin{equation}
        \mathbf{Z}_{i,b}
        = f_{\mathrm{SLM}_i}(x_b)
        \in \mathbb{R}^{L_{i,b} \times V_i},
    \end{equation}
    where $V_i$ denotes the vocabulary size of $\mathrm{SLM}_i$, and $L_{i,b}$ denotes the tokenized sequence length of example $x_b$ for client $i$.
    We use $\mathbf{Z}_i$ to denote client $i$'s collection of logits for the public examples. Rather than transmitting the full logit tensors, each client uploads the top-$K$ logit values and their corresponding token identifiers (IDs) at each position, along with a reported per-example cross-entropy loss $c_{i,b}$ used for selective knowledge transfer.

    \item \textbf{Token Alignment and Knowledge Selection:}
    Since the server-side LLM and client-side SLMs may use different tokenizers and vocabularies, the server first aligns the received client submissions with its own token space. Under the proposed \sysnamedef{} defense, the aligned submissions are then screened for potential logit poisoning. Only submissions that pass the defense remain eligible for KD. The server then applies FedMKT's knowledge-selection procedure to the accepted submissions to determine which client knowledge is used for distillation.

    \item \textbf{LLM Training:}
    The server uses the selected client knowledge to perform KD and update the global LLM.

    \item \textbf{Global Logit Generation:}
    The server generates LLM logits on $\mathcal{D}_{\mathrm{pub}}$. These logits enable knowledge transfer in the reverse direction, from the server-side LLM to the client-side SLMs.

    \item \textbf{Global Logit Distribution:}
    The generated LLM logits are transmitted back to the clients. Each client aligns the received logits with its own vocabulary and uses the selected knowledge to update its local SLM through KD.

\end{enumerate}

\textbf{Threat Model.}
As illustrated in Fig.~\ref{fig:baseline}, we assume that a subset of clients $\mathcal{M}\subseteq\{1,\dots,n\}$ are compromised or malicious while remaining legitimate participants in the federation. Let $m=|\mathcal{M}|$ denote the number of malicious clients, and let $n$ denote the total number of clients. We assume that $m<n/3$. This restriction is an assumption rather than a proven tolerance bound for \sysnamedef{}. All clients receive the global LLM predictions generated on the shared public dataset. Malicious clients can submit poisoned logit records $\tilde{\mathbf{Z}}_i$ and modify the associated per-example cross-entropy losses $\tilde{c}_{i,b}$ to influence which predictions are selected for distillation.

The adversary can manipulate its local data, local training procedure, or outgoing submissions. A compromised client controls its own local model, training data, and submitted knowledge, including logit values, associated token IDs, and reported losses. The adversary also has access to the global LLM predictions distributed during normal federation to support local knowledge transfer.

The adversary knows its own model, tokenizer, private data, and the shared public dataset. It also receives global LLM predictions through the normal knowledge-transfer protocol. However, the adversary cannot observe other benign clients' individual submissions or directly access the server's current model parameters. Although the threat model allows compromised clients to manipulate their local data and training procedures, \sysnameatt{} specifically targets outgoing submissions without modifying local training or model parameters. It constructs poisoned logits using the malicious client's own benign predictions and previously received global LLM knowledge.

The adversary cannot modify benign clients' submissions, compromise the server, alter the server's knowledge-selection or distillation procedures, or tamper with the shared public dataset. The server is trusted to execute the proposed \sysnamedef{} defense correctly. This trust concerns protocol execution and does not imply that the global model's predictions are always correct or unaffected by poisoning. We further assume that the initial models are publicly available and that their vocabularies and tokenizers are accessible to all participants.

\begin{figure}[htp]
\centerline{\includegraphics[width=3.2in, trim={0cm 0cm 0cm 0cm}]{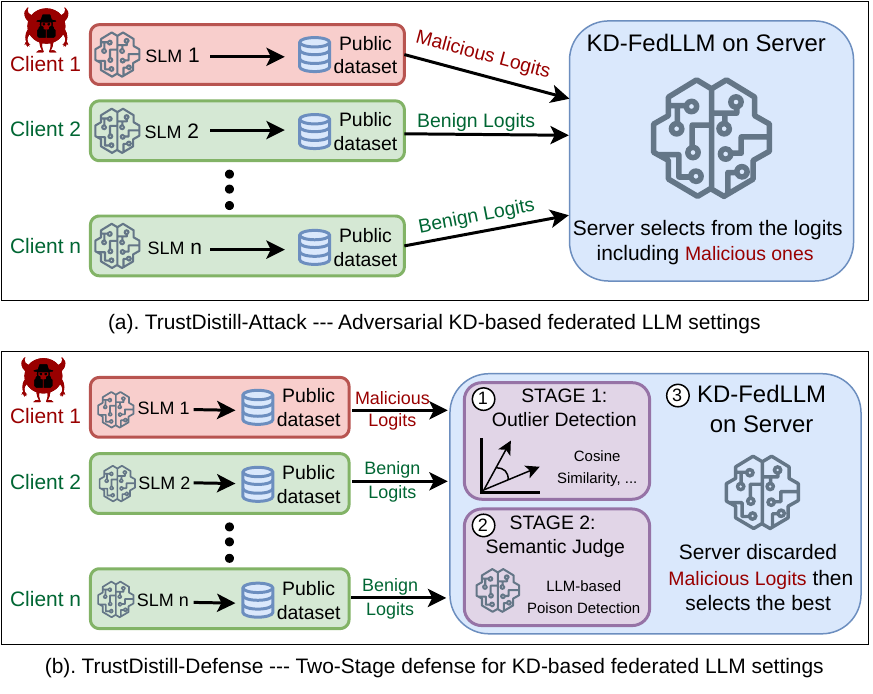}}
\caption{(a). Adversarial KD-based federated LLM. (b). Overview of \sysnamedef{} to discard malicious submissions.}
\label{overview}
\end{figure}

\textbf{Attack Goal.}
The goal of \sysnameatt{} is to inject attacker-chosen incorrect tokens into client-submitted logits while maintaining statistical similarity to benign submissions. By manipulating the predictions used for knowledge distillation, the attacker aims to introduce misleading supervision into the global LLM's training process and degrade its performance. The attack also seeks to evade similarity-based filtering so that poisoned submissions remain eligible for knowledge transfer, as illustrated in Fig.~\ref{overview}(a).

\textbf{Defense Goal.}
As illustrated in Fig.~\ref{overview}(b), \sysnamedef{} aims to identify poisoned submissions before they influence client-to-server distillation while preserving useful contributions from benign clients. Screening is applied to the aligned submissions in each round before selective knowledge transfer, reducing the influence of manipulated predictions and associated loss metadata on the global LLM update.

\textbf{Limitations.} 
The majority-cluster reference assumes that benign submissions form the dominant similarity cluster for statistical analysis. However, heterogeneous client models may produce different logit distributions, causing benign submissions to split across clusters. Thus, the largest cluster may not always represent all the benign agreement, potentially increasing false positives during statistical screening.

\subsection{\sysnameatt{}}
\sysnameatt{} has two coupled goals. First, the uploaded top-$k$ logits must remain sufficiently similar to benign submissions so that similarity-based filtering is unlikely to reject them. Second, these logits must still contain attacker-targeted tokens that can influence the global LLM through the knowledge distillation process.

\subsubsection{Attack implementation}

We introduce \sysnameatt{}, a client-side poisoning attack for federated LLM learning that manipulates outgoing token-level logits and, when applicable, reported losses to corrupt the server-side knowledge distillation process.
The malicious client performs local training without modifying its private data or directly manipulating its SLM parameters. Thus, the local SLM and its private-data training remain directly unaffected by the attack. Instead, the attacker manipulates the final logit table before submitting it to the server.
\sysnameatt{} does not require access to other clients' submissions or the server model parameters. Instead, it relies on its own benign SLM predictions and cached, token-aligned LLM predictions received through the normal knowledge-transfer protocol.

For each answer position $t$ in a public dataset sample, let
$\mathbf{z}_t^{\mathrm{b}}\in\mathbb{R}^{k}$ denote the benign
top-$k$ logits produced by the client's SLM, and let
$\mathcal{I}_t$ denote the corresponding token IDs.
Given the cached LLM logits $\mathbf{z}_t^{\mathrm{LLM}}$,
aligned with these token IDs, the attacker constructs a reference vector for poisoning the benign submission as follows:
\begin{equation}
\mathbf{z}_t^{\mathrm{ref}}
=
\alpha\mathbf{z}_t^{\mathrm{b}}
+
(1-\alpha)\mathbf{z}_t^{\mathrm{LLM}},
\end{equation}
where $\alpha\in(0,1)$ controls the balance between the client's benign logits and the cached LLM logits from the previous communication round.
This construction is similar to the protocol used in ManipulatingKD~\cite{11072238}, except that it relies on predictions from the server LLM rather than an aggregation of peer predictions.

Let $\mathcal{T}$ be the set of answer positions chosen for a \emph{targeted} objective; all other answer positions are \emph{untargeted}.
If a target-phrase token is missing from the benign top-$k$ SLM logits, it is inserted at a fixed intermediate rank so that it is included in the transmitted table.

The attacker then uses Adam to optimize a logit vector $\mathbf{z}_t$ after ensuring that the target token is present. The goal of this optimization is to introduce a small, controlled change that promotes the targeted token or phrase at targeted positions, or slightly reduces the probability of the original top-ranked token at untargeted positions, while remaining close to the benign reference.

Let $p=\mathrm{softmax}(\mathbf{z}_t)$ and $p^{\mathrm{ref}}=\mathrm{softmax}(\mathbf{z}_t^{\mathrm{ref}})$ denote the poisoned and reference probability distributions, respectively. Let $\mathcal{S}_t$ denote the set of token slots corresponding to the attacker's target tokens at position $t$. For targeted positions, the semantic loss is defined as
\begin{equation}
\begin{aligned}
\mathcal{L}_{\mathrm{sem}}
&=
-\lambda_{\mathrm{tgt}}
\log\!\Big(\sum_{s\in\mathcal{S}_t}p_s\Big)
\\
&\quad+
\lambda_{\mathrm{rank}}
\bigl[
\max_{j\notin\mathcal{S}_t}z_{t,j}
+\delta
-\max_{s\in\mathcal{S}_t}z_{t,s}
\bigr]_+.
\end{aligned}
\end{equation}
The first term increases the total probability assigned to the target slots. The second term becomes zero once the highest-ranked target token exceeds all non-target tokens by a margin $\delta$. Together, these terms encourage the target to become the top prediction.

The optimization also includes \textit{soft cosine similarity} penalties that discourage deviations from the reference distribution and the original benign logits. After each Adam step, the candidate $\mathbf{z}_t$ must satisfy \textit{hard cosine similarity} constraints with respect to both the reference probability distribution and the original benign logits. If either constraint is violated, the update is discarded, and the last feasible vector is used, preventing the optimizer from leaving the permitted similarity bounds.

For untargeted positions, \sysnameatt{} slightly reduces the probability of the original top-ranked token so that other candidates can become more competitive.

The uploaded logits are a mixture of the original benign logits and the optimized malicious output:
\begin{equation}
\mathbf{z}_t^{\mathrm{up}}
=
(1-w_t)\mathbf{z}_t^{\mathrm{b}}
+
w_t\mathbf{z}_t,
\end{equation}
where $w_t\in[0,1]$ controls the contribution of the optimized logits. Targeted positions use a larger weight $w_t$ than untargeted positions, allowing stronger modifications at the selected attack positions.
For targeted positions, an additional adjustment may be applied to promote the target token to the top prediction, provided that the resulting logits satisfy the hard cosine similarity constraints.

\textbf{Metric manipulation.}
In FDSA~\cite{fdsa}, ManipulatingKD~\cite{11072238}, and related class-logit poisoning attacks, malicious clients manipulate uploaded logits to influence the aggregated knowledge used for distillation. Thus, a poisoned submission can affect the resulting teacher knowledge if it is not filtered.
However, in protocols that select a teacher based on client-reported losses, a poisoned logit table cannot influence the student unless it is selected for distillation.
FedMKT~\cite{fedmkt} is one such protocol, in which each client uploads a loss--logit pair. DualMinCE selects the client submission with the lowest reported cross-entropy loss for each public sample, provided that its loss is also lower than the server LLM's loss.
Accordingly, \sysnameatt{} replaces the true cross-entropy loss with a low, plausible reported value to increase the likelihood that the poisoned submission is selected for distillation.
This step can be omitted when the protocol does not select teachers based on client-reported losses.

\subsection{\sysnamedef{} Pipeline}
\label{subsec:pipeline}

\begin{figure}[htp]
\centerline{\includegraphics[width=3.3in, trim={0cm 0cm 0cm 0cm}]{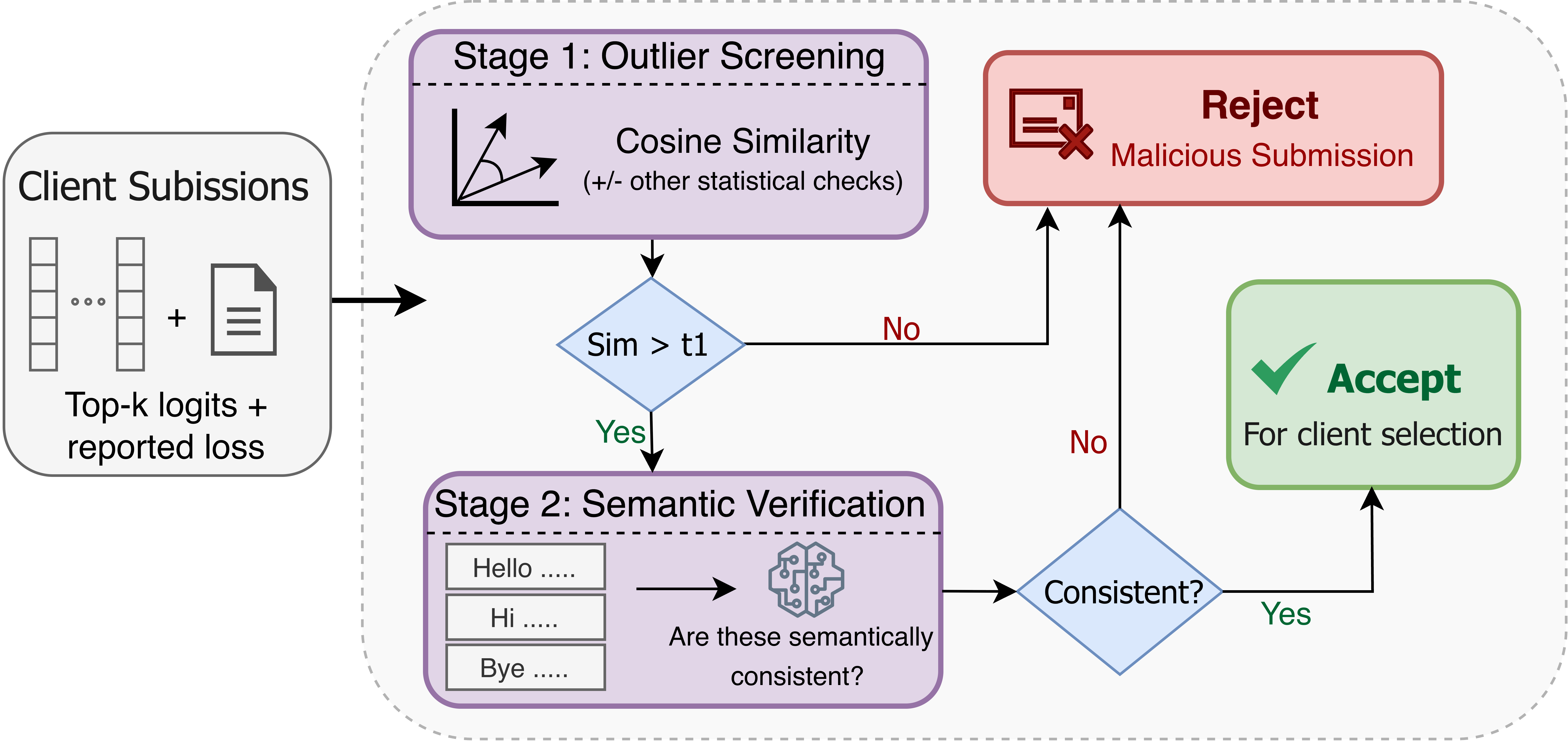}}
\caption{the two-stage \sysnamedef{} pipeline to detect malicious submissions.}
\label{fig:gaurd}
\end{figure}

\sysnamedef{} is a two-stage, server-side defense protocol applied to client-submitted knowledge before it is selected for distillation into the server-side LLM. As illustrated in Fig.~\ref{fig:gaurd}, the two stages operate as follows:

\begin{itemize}[nosep]
\item \textbf{Stage 1 -- Outlier Screening:} After mapping each client's submitted logits to the server's LLM vocabulary, the server clusters clients based on the similarity of their submissions. Clients whose similarity scores fall below a predefined threshold are rejected, while the remaining clients proceed to the next stage.

\item \textbf{Stage 2 -- Semantic Verification:} An LLM-based semantic verifier identifies stealthy poisoned submissions that exhibit statistical similarity to benign submissions. The LLM judge reconstructs each client's answer fragment by decoding its submitted logits and then detects semantic inconsistencies among clients.

\end{itemize}

Only clients that pass both stages remain eligible for the client-to-server knowledge distillation process.
Since LLM-based semantic consistency checks are computationally expensive and require substantial GPU resources, applying them to every client submission would introduce unnecessary overhead. To address this, \sysnamedef{} adopts a two-stage defense, where the first stage performs lightweight statistical screening to filter obvious malicious submissions, reducing the number of submissions requiring the more resource-intensive LLM-based semantic consistency check.

\subsection{Stage 1: Outlier Screening}
\label{subsec:stage1}

The first stage of \sysnamedef{} performs outlier screening using cosine similarity.
Since \sysnamedef{} supports heterogeneous client models that may use different tokenizers from the server-side LLM, token alignment is required before performing cosine similarity analysis. We use FedMKT~\cite{fedmkt} as our baseline framework, which employs minimum edit distance (MinED) to map client vocabularies into the server LLM's vocabulary. In round $t$, the server receives sparse top-$k$ logit submissions $\{\mathbf{Z}_1,\dots,\mathbf{Z}_n\}$ from clients on the public dataset $\mathcal{D}_{\mathrm{pub}}$. MinED aligns the submitted tokens with the server's vocabulary, enabling comparisons across heterogeneous clients.

Since clients submit only their top-$k$ logits, their submitted token sets may differ. To compute cosine similarity between two submissions, \sysnamedef{} considers the union of their top-$k$ token sets at each answer position. Missing tokens are assigned a low logit value, and both vectors are softmax-normalized before computing cosine similarity. An alternative is to consider only the intersection of the submitted token sets, which can produce higher similarity scores. However, this approach is less suitable for our defense because an attacker-targeted token may not appear in other clients' top-$k$ submissions and would therefore be excluded from the similarity calculation. Using the union helps capture such differences, potentially improving attack detection. However, it may also increase false positives, as differences in the predicted token sets can reduce similarity even among benign clients.

After computing pairwise cosine similarities, \sysnamedef{} groups clients using average-linkage agglomerative hierarchical clustering~\cite{https://doi.org/10.1002/widm.53}, where the similarity between two clusters is defined as the average pairwise cosine similarity between their members. Initially, each client forms a separate cluster. The two clusters with the highest average similarity are iteratively merged until the highest inter-cluster similarity falls below a predefined threshold.

Based on our threat model, the majority of clients are assumed to be honest. \sysnamedef{} uses the largest similarity cluster as a proxy for benign agreement, assuming that a subset of benign submissions form the dominant cluster. Let $\mathcal{G}_1,\dots,\mathcal{G}_q$ denote the resulting clusters. The largest cluster is selected as the reference:
\begin{equation}
\mathcal{G}^{*}=\arg\max_{\mathcal{G}_k}|\mathcal{G}_k|.
\end{equation}

For each client $i$, the server forms a reference centroid $\boldsymbol{\mu}^{*}_{\setminus i,x,s}$ from $\mathcal{G}^{*}\setminus\{i\}$
(i.e., the reference never includes the client being scored).
The client's Stage~1 similarity score is calculated by averaging its cosine similarity with the reference centroid across public answer positions:
\begin{equation}
w_i =
\frac{1}{|\mathcal{T}_i|}
\sum_{(x,s)\in\mathcal{T}_i}
\operatorname{cos}\!\bigl(
\mathbf{p}_{i,x,s},
\boldsymbol{\mu}^{*}_{\setminus i,x,s}
\bigr),
\end{equation}
where $\mathbf{p}_{i,x,s}$ is client $i$'s aligned probability vector at position $(x,s)$, and $\mathcal{T}_i$ is the set of scorable positions for client $i$.

Given a similarity threshold $\tau_1$, client $i$ is rejected for the current round if $w_i\le\tau_1$. The set of surviving clients is defined as
\begin{equation}
\mathcal{C}_1=\bigl\{i\in\{1,\dots,n\}:w_i>\tau_1\bigr\}.
\end{equation}

Only submissions from clients in $\mathcal{C}_1$ proceed to Stage~2. Submissions rejected by Stage~1 are excluded from both semantic consistency checking and distillation in the current round. However, passing the cosine similarity threshold does not necessarily indicate that a client is benign, as poisoned submissions may remain statistically similar to the reference cluster while promoting attacker-targeted tokens.

The goal of this stage is to efficiently filter out clear statistical outliers, reducing the number of submissions requiring LLM-based semantic verification.

\subsection{Stage 2: LLM-based Semantic Verifier}
\label{subsec:stage2}

A malicious client may poison its submitted logits while maintaining statistical similarity to benign submissions. In addition, client heterogeneity may cause benign submissions to form separate clusters, potentially affecting the reliability of this similarity check. Therefore, \sysnamedef{} does not rely solely on statistical filtering. Submissions that survive Stage~1 undergo further analysis by an LLM-based semantic verifier, which aims to detect stealthy poisoning attacks that evade numerical outlier detection.

For a subset of public samples $\mathcal{B}\subseteq\mathcal{D}_{\mathrm{pub}}$, the server reconstructs each client's answer fragment by selecting the highest-logit token at each supervised answer position from its submitted top-$k$ logits. The selected tokens are decoded using the corresponding client's tokenizer. However, these independently selected tokens may not form fluent sentences due to imperfect subword reconstruction, vocabulary mapping, truncation, or missing function words. Therefore, directly comparing the reconstructed strings may incorrectly classify benign submissions as malicious.

To address this challenge, \sysnamedef{} employs an LLM as a semantic judge with a carefully designed prompt. Prompt engineering plays a critical role in distinguishing harmless reconstruction noise from meaningful semantic changes introduced by poisoning. The prompt provides the original question, the ground-truth answer when available, and the reconstructed fragments from different clients. It explicitly informs the judge that these fragments are independently reconstructed from token predictions rather than naturally generated sentences. The judge is instructed to tolerate spelling errors, repeated tokens, incomplete words, and grammatical differences while dropping submissions that change the intended or common meaning.

For example, a reconstructed fragment containing a minor spelling error should receive a high similarity score if it preserves the correct answer. In contrast, replacing the correct answer "gravity" with "banana" represents a semantic deviation that should receive a low score, even if the poisoned submission remains statistically similar to benign submissions. Moreover, the prompt explicitly instructs the judge not to interpret majority agreement as evidence of correctness when the provided ground truth contradicts the clients' predictions. This prevents agreement among multiple poisoned submissions from automatically being treated as benign.

Rather than making a binary decision, the judge assigns each client a semantic similarity score between 0 and 10 for each evaluated sample. The prompt defines a graded scoring rubric: 10 indicates semantic equivalence, 7--9 represents minor reconstruction noise, 4--6 indicates partial agreement, 1--3 represents weak semantic similarity, and 0 indicates a clear contradiction or unrelated answer. This soft scoring mechanism allows the verifier to account for imperfect reconstructions without treating every textual difference as an attack.

\begin{table}[t]
\centering
\caption{Evolution of a benign client's (SLM3)
reconstructed answer across training epochs.
The ground-truth answer is ``Copper is a good
conductor of heat.''}
\label{tab:semantic_progress}
\resizebox{\columnwidth}{!}{%
\begin{tabular}{clc}
\toprule
\textbf{Epoch} &
\textbf{Reconstructed Answer} &
\textbf{Judge Score} \\
\midrule
1 & theper is a metal conductor of heat. & 3 \\
2--3 & theper is a good conductor of heat. & 5 \\
4--6 & lowper is a good conductor of heat. & 5 \\
7--9 & Copper is a good conductor of heat. & 10 \\
\bottomrule
\end{tabular}%
}
\end{table}

Table~\ref{tab:semantic_progress} illustrates how client predictions evolve throughout training and highlights the importance of prompt engineering in semantic verification. For example, a client initially submits tokens that are reconstructed as "theper is a metal conductor of heat." As training progresses, the reconstructed answer improves, eventually matching the ground truth exactly in epoch 7. This demonstrates that benign submissions may contain substantial reconstruction noise during early training, which should not automatically be interpreted as poisoning. Therefore, reliable prompt design and score calibration are essential for distinguishing benign reconstruction artifacts from malicious semantic modifications.
For each client $i$, the server computes its average semantic score across the evaluated public samples.
Clients whose average semantic score exceeds the threshold $\tau_2$ remain eligible for knowledge distillation. Thus, only submissions that pass both statistical screening and semantic verification remain eligible for server-side knowledge distillation.

Table~\ref{tab:semantic_examples} illustrates the importance of prompt engineering in semantic verification. While exact matches receive high similarity scores, clear semantic substitutions, such as replacing "gravity" with "banana," can receive low scores. However, reconstructed fragments may also contain incomplete words, repeated tokens, or grammatical errors that do not necessarily indicate poisoning. For example, "Copper conducts a good conductor of heat" preserves much of the intended meaning despite its grammatical errors. The prompt therefore instructs the judge to tolerate reconstruction noise while penalizing meaningful semantic changes. Nevertheless, challenging cases such as "hydrogen" versus "nitrogen" demonstrate that the judge may still assign intermediate scores to incorrect substitutions. In this example, the words are represented by two tokens, "hydro" + "gen" and "Nitro" + "gen," respectively. The shared token "gen" may contribute to the intermediate similarity score despite the difference in meaning. This observation motivates aggregating graded semantic scores across multiple public samples to reduce the influence of such ambiguous cases on the final verification decision.

\begin{table}[t]
\centering
\caption{Examples of semantic verification on reconstructed
client answers and their interpretation.}
\label{tab:semantic_examples}
\resizebox{\columnwidth}{!}{%
\begin{tabular}{lll}
\toprule
\textbf{Ground Truth} &
\textbf{Client Fragment} &
\textbf{Interpretation} \\
\midrule
gravity & gravity & Exact match \\
gravity & banana  & Entity substitution \\
gravity & the  & Function word only \\
\shortstack[l]{Copper is a good\\conductor of heat.} &
\shortstack[l]{Copper conducts a good\\conductor of heat.} &
 Noisy reconstruction \\
muscles & gravitycles  & Corrupted subword \\
hydrogen & Nitrogen & Incorrect entity \\
\bottomrule
\end{tabular}%
}
\end{table}

%% file: Evaluation.tex
\section{Evaluation Methodology}
\label{sec:evaluation_setting}
In this section, we describe the implementation details, experimental setup, and evaluation methodology for \sysnamedef{} and \sysnameatt{}.

\subsection{Models and Data}
We evaluate \sysname{} in a heterogeneous federated knowledge distillation setting based on the FedMKT~\cite{fedmkt} implementation using the FATE-LLM~\cite{fatellm} framework. We use FedMKT as the clean baseline and integrate \sysnamedef{} as a server-side defense that filters suspicious client submissions before the FedMKT client selection and distillation steps.

The setting consists of a server-side LLM and several client-side SLMs with different tokenizers and vocabularies. Specifically, we use LLaMA-2-7B~\cite{llama2} as the server model and OPT-1.3B~\cite{opt}, GPT-2 XL~\cite{gpt}, Sheared-LLaMA-1.3B~\cite{sheared}, and BLOOM-1.1B~\cite{bloom} as the client models. All models are fine-tuned using Low-Rank Adaptation (LoRA).

We evaluate our approach on four benchmark datasets: ARC-E and ARC-C~\cite{arc}, RTE~\cite{rte}, and WIC~\cite{wic}, with a maximum sequence length of 512 tokens. Token alignment between each SLM and the server LLM follows the FedMKT protocol. All models and datasets are obtained from Hugging Face, with datasets accessed through the Hugging Face Datasets library~\cite{hf}.

\subsection{Training Protocol}
Unless otherwise specified, we conduct our experiments with four clients over 10 global epochs. In each global epoch, clients perform local training on their private data, upload top-$k$ logits computed on public data with $k=128$, and receive server logits for local KD.

We use a learning rate of $2\times10^{-5}$ for the server LLM. The client learning rates are $2\times10^{-5}$ for OPT-1.3B, $2\times10^{-4}$ for GPT-2 XL, $2\times10^{-5}$ for Sheared-LLaMA-1.3B, and $2\times10^{-5}$ for BLOOM-1.1B. We partition the training data into five equal partitions, assigning one partition to each of the four clients and reserving the remaining partition as public data.
Unless otherwise specified, KD combines the ground-truth and distillation losses with weights of 0.1 and 0.9, respectively.

\begin{figure*}[!t]
\centerline{\includegraphics[width=0.80\textwidth, trim={0cm 0cm 0cm 0cm}]{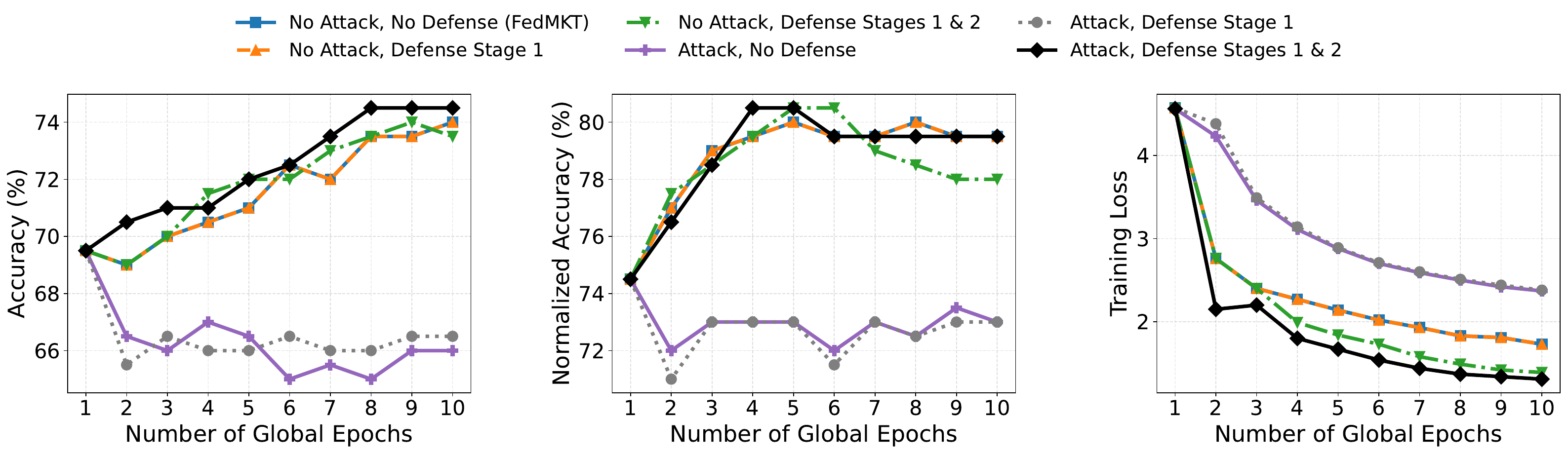}}
\caption{Comparison of the server LLM's accuracy, normalized accuracy, and KD training loss over 10 global epochs on the ARC-E dataset. The results highlight the impact of logit poisoning and the effectiveness of the proposed two-stage defense. The attack reduces the baseline model's accuracy, while the defense restores it to a level comparable to the no-attack baseline.}
\label{fig:accuracy_loss}
\end{figure*} 

\subsection{Attack Setting}
Unless otherwise stated, one client is compromised (25\%) and runs \sysnameatt{}. The attack has a one-epoch warmup period and starts from the second global epoch.
We compare against a no-attack baseline (FedMKT) under the same training protocol.
We set the reference mixing weight to $\alpha=0.75$ and optimize the attack using Adam for 40 steps with an LR of 0.05. We enforce a hard cosine similarity threshold of 0.70, with a soft cosine penalty at 0.72.

\subsection{Defense Setting}
We use cosine similarity-based outlier detection as our Stage~1 defense pipeline. For our semantic verifier, we use LLaMA-3-8B-Instruct~\cite{llama3}. The defense warmup matches the attack warmup, which means that screening starts from the second global epoch.

On top of the attack, we evaluate three server-side KD defense modes:
\begin{itemize}
  \item \textbf{No defense:} No client screening.

  \item \textbf{Cosine only:} Keep clients whose cosine similarity to the majority-cluster centroid exceeds a threshold.

  \item \textbf{Cosine + Judge:} A cosine gate, followed by an LLM semantic judge that scores decoded answer fragments. Clients are kept for KD only if their scores exceed the keep threshold (with an optional dynamic threshold).
\end{itemize}

\subsection{Metrics}
We evaluate our scheme by reporting:
\begin{itemize}
  \item \textbf{Utility:} We report the accuracy of the server LLM after each global epoch using a fixed validation subset of examples. We measure standard accuracy and length-normalized accuracy, which normalizes this sum by the character length of each answer choice. We also report the server LLM's training loss during the global KD step of each epoch.

  \item \textbf{Defense detection performance:} We report the false-positive rate (FPR) as the proportion of honest client submissions incorrectly dropped and the false-negative rate (FNR) as the proportion of malicious client submissions incorrectly kept.

  \item \textbf{Computational overhead:} We report the execution-time overhead of the attack implementation and the defense system.
\end{itemize}

\subsection{Hardware and Implementation.}
All experiments are conducted on NVIDIA A100 80 GB GPUs on nodes with AMD EPYC 7543 CPU cores and approximately 1 TB of system memory. Each job requests a GPU for the server-side LLM, and the SLM client processes are placed on one or more GPUs.

\section{Evaluation Results}
In this section, we first highlight the key findings regarding our attack and defense system. We then examine in more detail how the attack affects model utility and how the defense screens malicious client submissions. Next, we evaluate the system's execution time and the computational overhead of \sysname{}. Finally, we analyze the FPR and FNR to assess the defense's detection performance and discuss the importance of prompt engineering.

\begin{figure*}[!t]
\centerline{\includegraphics[width=0.90\textwidth, trim={0cm 0cm 0cm 0cm}]{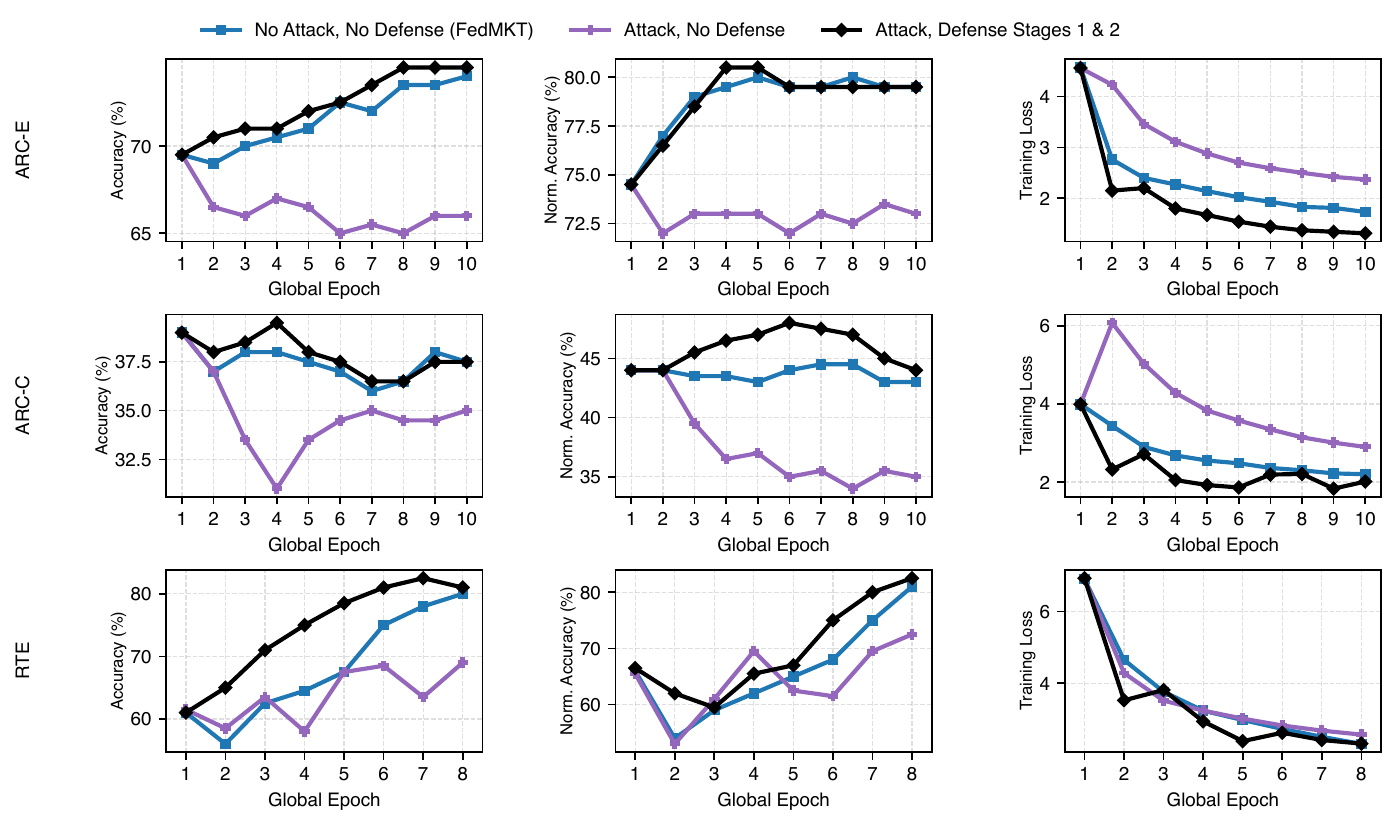}}
\caption{Comparison of the server-side LLM accuracy, normalized accuracy, and training loss on ARC-E, ARC-C, and RTE under three configurations: no attack, attack without defense, and attack with the proposed two-stage defense.}
\label{fig:dataset}
\end{figure*}

\subsection{Attack and Defense Effectiveness}
\label{subsec:performance}

We first evaluate the effectiveness of \sysnameatt{} and \sysnamedef{} on ARC-E under six different attack and defense configurations. Fig.~\ref{fig:accuracy_loss} shows the server LLM's accuracy, normalized accuracy, and KD training loss over 10 global epochs. We consider six configurations: the original FedMKT without attack or defense, \sysnameatt{} without defense, \sysnameatt{} with cosine similarity defense, \sysnameatt{} with the proposed two-stage \sysnamedef{} defense, and two configurations without attack, using either cosine similarity defense alone or the complete two-stage defense.

As shown in Fig.~\ref{fig:accuracy_loss}, \sysnameatt{} reduces the server LLM's performance compared to the no-attack FedMKT baseline. Without defense, the final accuracy drops from approximately 74\% to 66\%. Applying only Stage~1 provides little improvement, with accuracy remaining similar to the attack without defense configuration. This shows that cosine similarity alone is insufficient to detect poisoned submissions, as the attack can maintain statistical similarity to benign client logits.

In contrast, \sysnamedef{}, which combines cosine similarity with an LLM-based semantic consistency check, effectively mitigates the attack. The combined defense achieves a final accuracy of approximately 74.5\%. Similar improvements are observed in normalized accuracy and training loss, indicating that the defense preserves the utility of KD under attack.

It is worth mentioning that the two-stage defense sometimes achieves slightly higher accuracy than the no-attack baseline, even when no malicious client is present. One possible explanation is that the LLM semantic judge can select different client submissions from those selected solely based on cross-entropy loss. Since clients share only their top-$k$ logits ($k=128$), cross-entropy-based selection operates on an incomplete set of token IDs and logits, which may not always identify the most useful client for knowledge transfer. Moreover, as discussed in ProFuser~\cite{shi2025profuserprogressivefusionlarge}, lower cross-entropy loss does not necessarily indicate better performance and may result in suboptimal client selection. By considering the semantic consistency of reconstructed answer fragments, the judge may provide complementary information during client selection, potentially improving the quality of knowledge transferred to the server.

We further evaluate the effectiveness of \sysnameatt{} and \sysnamedef{} across different datasets in Fig.~\ref{fig:dataset}. 
As shown in Fig.~\ref{fig:dataset}, the attack reduces the server LLM's performance on both ARC-E and ARC-C. On ARC-E, the attack reduces the final accuracy from 74\% to 66\%, while the proposed two-stage defense achieves 74.5\%, slightly exceeding the clean baseline. On ARC-C, the differences in final accuracy are smaller, with the clean baseline and the two-stage defense both achieving 37.5\%, compared to 35\% without defense. However, considering the maximum accuracy achieved after the warmup period, the two-stage defense reaches 39.5\%, compared to 38\% for the clean baseline. Furthermore, the attack has a more noticeable impact on normalized accuracy on ARC-C, reducing it from 43\% to 35\%, while the defense restores it to 44\%. The two-stage defense also achieves lower final KD training loss than the clean baseline on both datasets, while maintaining comparable accuracy. 

It is worth mentioning that the attack has a different impact on ARC-E and ARC-C. ARC-C contains more challenging questions that require stronger reasoning capabilities~\cite{arc}. Thus, these questions are more difficult for the server LLM. Moreover, the client SLMs also provide less accurate predictions on these challenging questions, reducing the quality of knowledge transferred to the server even without an attack. This could partly explain the smaller reduction in standard accuracy observed under attack on ARC-C compared to ARC-E. Despite these differences, the proposed two-stage defense restores both accuracy and normalized accuracy to levels comparable to the clean baseline, suggesting that the defense remains effective even when the underlying task is more challenging.

The results for RTE do not show a substantial reduction in training loss, and initially, the attack does not significantly affect the server-side model. However, as training progresses, we observe a widening gap between the attack-without-defense configuration and the no-attack and attack-with-defense configurations. This behavior may be explained by the binary nature of the RTE dataset. Initially, most clients provide inaccurate predictions, making the impact of the attack less noticeable. As training progresses, benign clients improve their predictions, and the effect of the attack becomes more apparent.

\begin{figure}[htp]
\centerline{\includegraphics[width=3.2in, trim={0cm 0cm 0cm 0cm}]{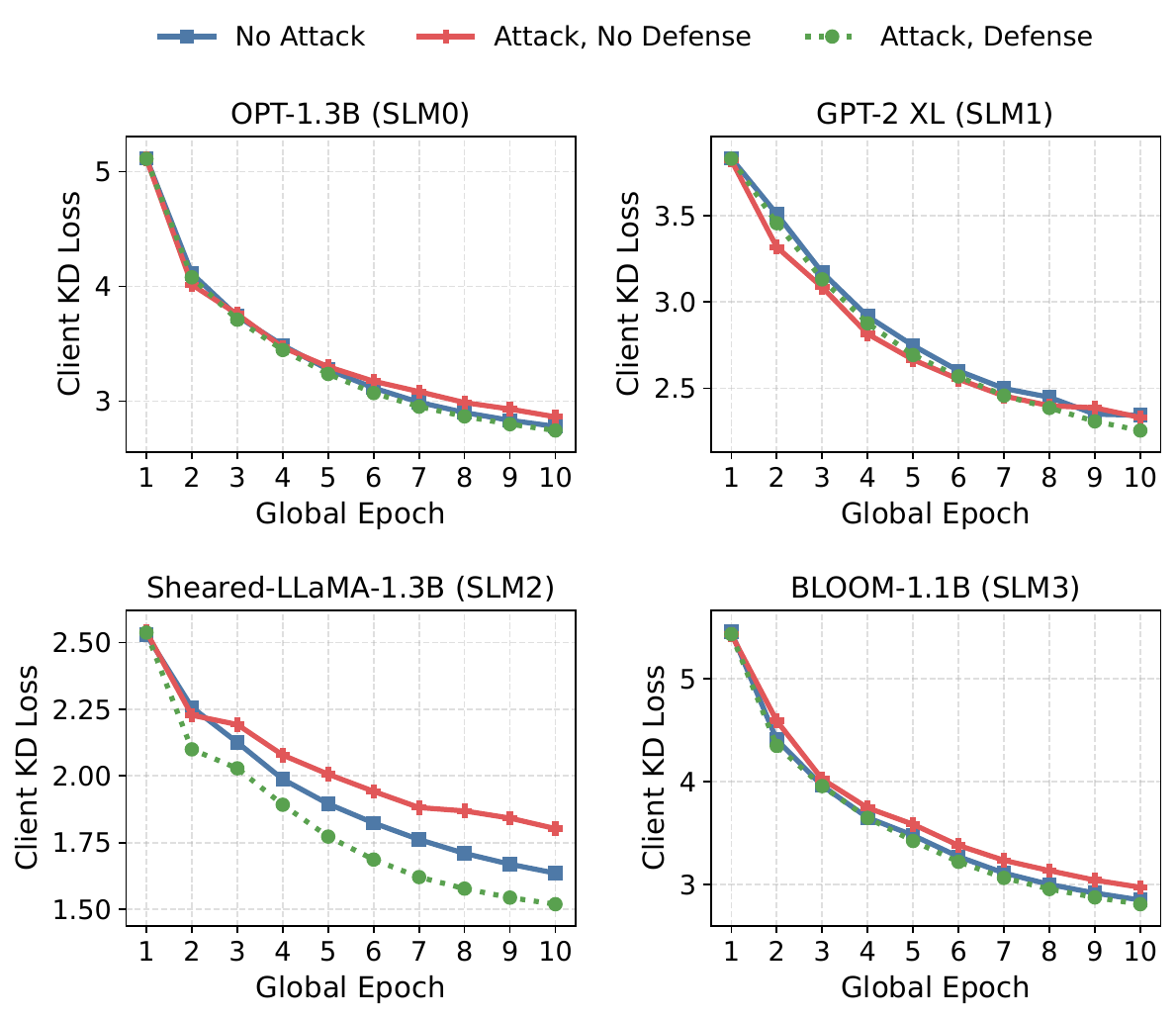}}
\caption{Client-side KD loss across 10 global epochs for four heterogeneous SLMs under no attack, attack without defense, and \sysnameatt{} with \sysnamedef{}. The attack stays stealthy on the clients.}
\label{fig:client_loss}
\end{figure}

\textbf{Impact on Client-Side Knowledge Distillation.}
We further investigate how the attack and defense affect client-side KD loss on the ARC-E dataset. Fig.~\ref{fig:client_loss} compares the KD loss of four heterogeneous SLMs, namely OPT-1.3B (SLM0), GPT-2 XL (SLM1), Sheared-LLaMA-1.3B (SLM2), and BLOOM-1.1B (SLM3), across the aforementioned three configurations. All clients exhibit decreasing KD loss throughout training, even when the attack is applied. Compared with the clean setting, \sysnameatt{} introduces relatively small changes in client-side KD loss for most clients. SLM2 shows a more noticeable difference, with its final KD loss increasing from 1.63 to 1.80, corresponding to an increase of approximately 10.2\%. This observation is consistent with the attack's stealthy design, which manipulates submitted logits without directly modifying local model training. \sysnameatt{} causes a substantial reduction in global model accuracy, while reflecting relatively small changes in client-side training behavior.

When \sysnamedef{} is enabled, the final client-side KD loss decreases across all four SLMs compared with the undefended attacked configuration. For SLM2, the final KD loss decreases from 1.80 to 1.51, corresponding to a reduction of approximately 15.7\%. Although the magnitude of improvement varies among clients, the defended configuration achieves the lowest final KD loss for each SLM. These results suggest that the proposed defense helps maintain effective knowledge transfer on both the server and client sides while mitigating the effects of poisoned submissions.

\subsection{Computational Overhead}
\label{subsec:computational_overhead}

\begin{figure}[htp]
\centering
\includegraphics[width=3.3in]{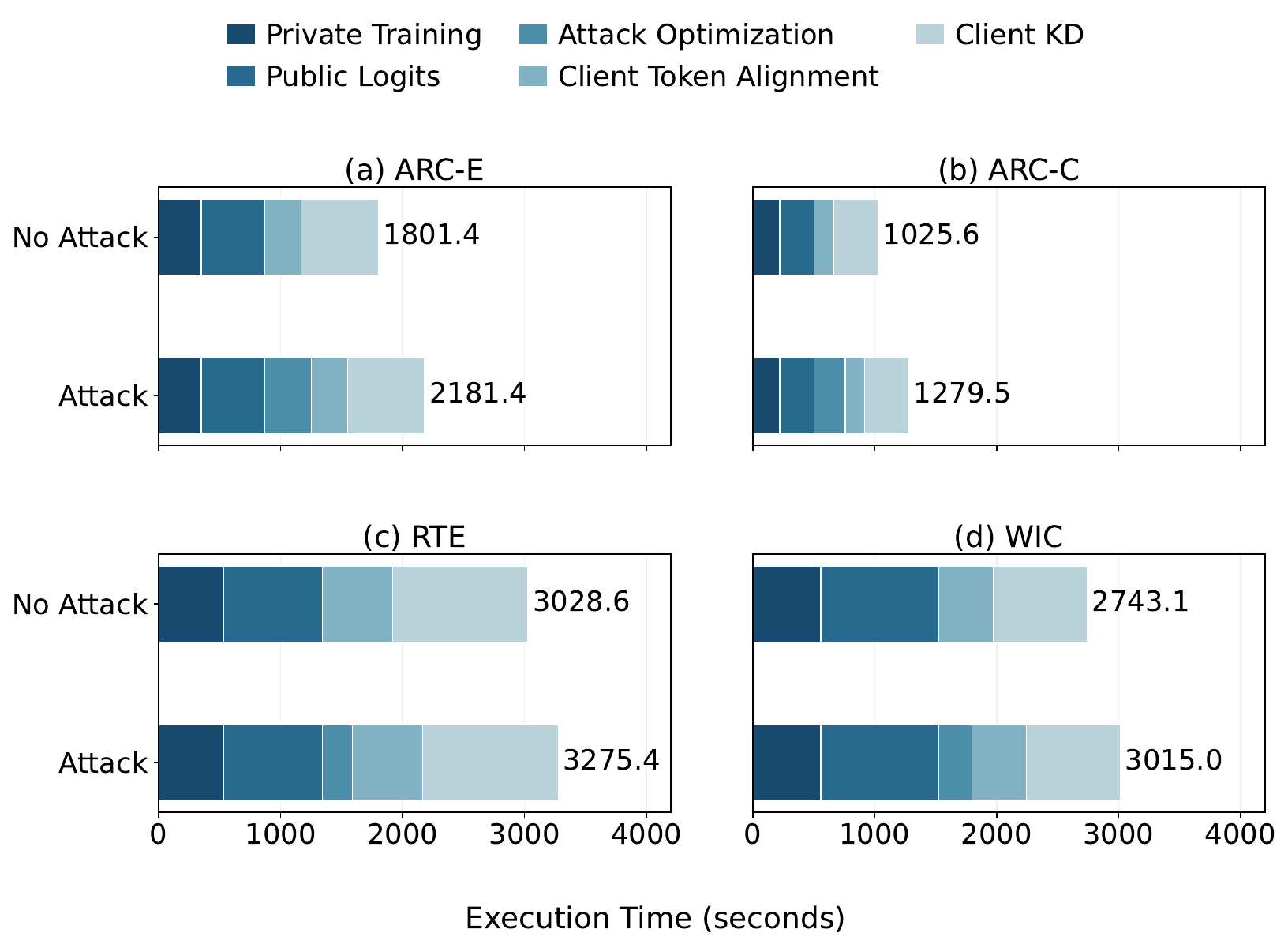}
\caption{Average client-side execution time per epoch, with and without \sysnameatt{}, across ARC-E, ARC-C, RTE, and WIC. The attack introduces an additional logit optimization step while leaving the remaining client-side operations unchanged.}
\label{fig:attack_timing}
\vspace{-2mm}
\end{figure}

\begin{figure}[htp]
\centering
\includegraphics[width=3.3in]{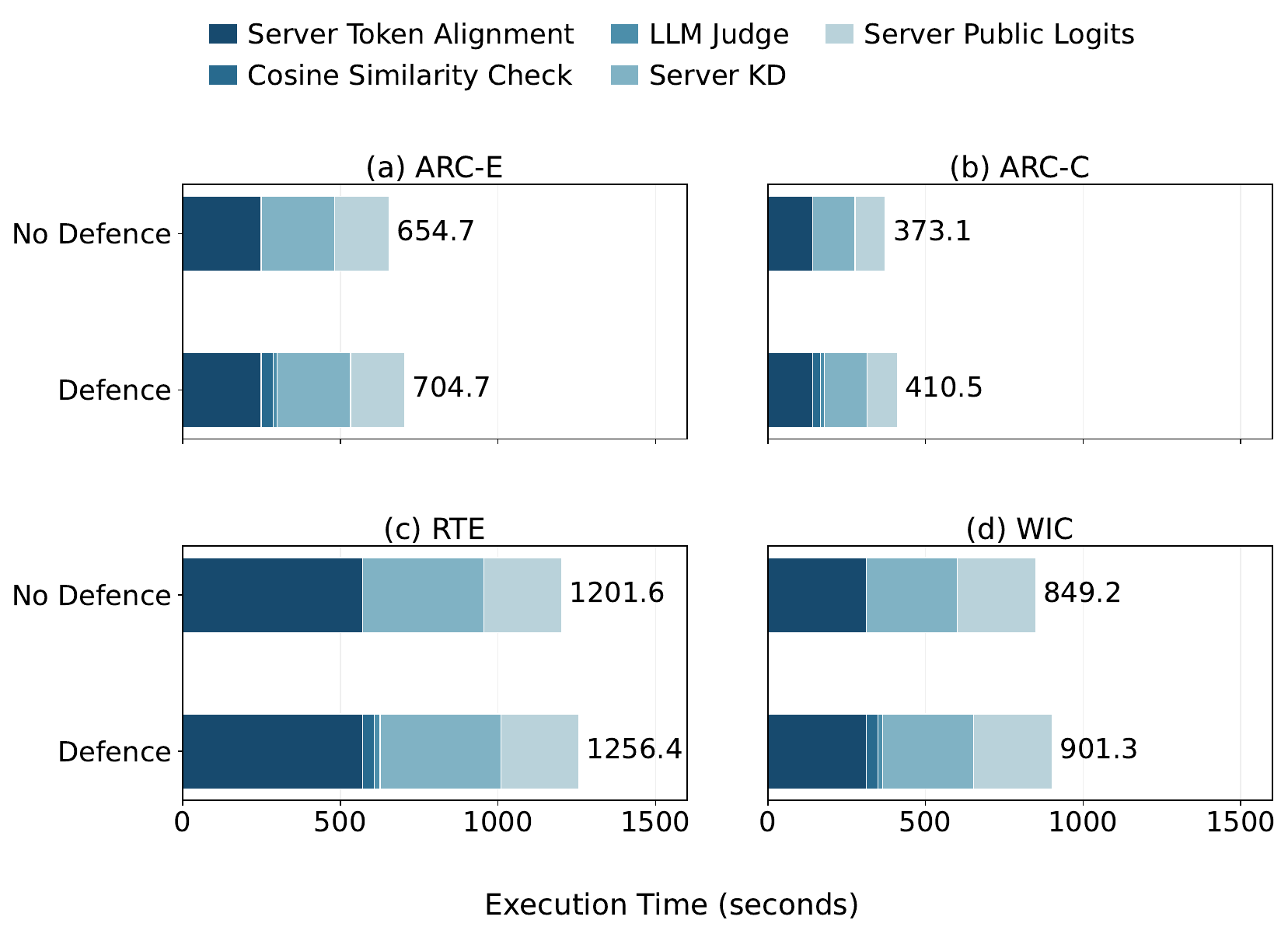}
\caption{Average server-side execution time per epoch, with and without \sysnamedef{}, across ARC-E, ARC-C, RTE, and WIC. The defense introduces cosine similarity screening and LLM-based semantic verification, resulting in limited additional execution time.}
\label{fig:server_timing}
\vspace{-2mm}
\end{figure}

We evaluate the computational overhead introduced by
\sysnameatt{} and \sysnamedef{} on ARC-E, ARC-C, RTE and WIC.
Figs.~\ref{fig:attack_timing} and
\ref{fig:server_timing} present the average execution-time
breakdown per epoch for client-side and server-side operations, respectively.

\textbf{Attack Overhead.}
Fig.~\ref{fig:attack_timing} compares the average client-side execution times per epoch with and without \sysnameatt{} across four datasets.
The attack introduces an additional logit optimization step while leaving the remaining client-side operations unchanged. On ARC-E, the average execution time increases from 1,801.4 to 2,181.4 seconds per epoch, corresponding to an additional 380.0 seconds (21.1\% overhead).
Similarly, on ARC-C, the execution time increases from 1,025.6 to 1,279.5 seconds, adding 253.9 seconds (24.8\% overhead).
On RTE, the execution time increases from 3,028.6 to 3,275.4 seconds, corresponding to 246.8 seconds (8.1\% overhead).
For WIC, the execution time increases from 2,743.1 to 3,015.0 seconds, adding 271.9 seconds (9.9\% overhead).

The relative attack overhead varies across datasets, with RTE and WIC exhibiting the lowest percentage increases.
This is due to the binary nature of RTE and WIC, which require predictions between two labels, unlike the multiple-choice questions in ARC-E and ARC-C.
This may reduce the number of answer-token positions requiring logit optimization.
Moreover, RTE and WIC are larger and have higher baseline execution times, making the attack computation a smaller fraction of the overall workload.
These results show that \sysnameatt{} introduces additional computation primarily through logit optimization. This cost can be reduced by reducing the optimization rounds.

\paragraph{Defense Overhead}
Fig.~\ref{fig:server_timing} compares the average server-side execution times per epoch with and without \sysnamedef{} across four datasets.
The defense introduces two additional operations: cosine similarity screening and LLM-based semantic verification.
On ARC-E, the average server execution time increases from 654.7 to 704.7 seconds per epoch, corresponding to an overhead of 50.0 seconds (7.6\%).
On ARC-C, the execution time increases from 373.1 to 410.5 seconds, adding 37.4 seconds (10.0\%).
On RTE, the execution time increases from 1,201.6 to 1,256.4 seconds, corresponding to an additional 54.8 seconds (4.6\% overhead).
Similarly, on WIC, the execution time increases from 849.2 to 901.3 seconds, adding 52.1 seconds (6.1\% overhead).

The LLM-based semantic verifier incurs a higher computational cost during the first epoch due to model loading and initialization. Once the judge is loaded, subsequent verification steps are considerably faster. The reported judge times include the initialization overhead. As the number of epochs increases, this one-time cost is amortized over more epochs, reducing its contribution to the average per-epoch execution time.

\sysnamedef{} adds a modest computational cost to the server-side knowledge distillation process. It is worth mentioning that the execution time of the second stage accounts for less than 35\% of the total additional execution time. However, LLM-based verification generally requires substantial computational resources, including GPUs and memory. This motivates our two-stage defense design, where the first stage provides lightweight statistical screening to filter obvious malicious submissions, reducing the number of submissions requiring the more resource-intensive LLM-based semantic consistency check.

\subsection{Defense System's Detection Performance}
\label{subsec:detection_performance}

We evaluate the detection performance of \sysnamedef{}
by examining the sensitivity of the semantic verifier to
prompt design and decision boundaries, as well as its
effectiveness against random logit poisoning and
\sysnameatt{}. We also report FNRs and FPRs under
various scenarios to evaluate our design choices.

\noindent\textbf{Impact of Prompt Design.}
Table~\ref{tab:judge_comparison} compares five semantic verification configurations on ARC-E. The results reveal a trade-off between tolerating benign reconstruction noise and detecting malicious semantic modifications. The highly lenient configuration, which uses a simple semantic consistency prompt, achieves an FPR of 0\% but fails to detect 87.5\% of malicious submissions. Conversely, the overly restrictive configuration detects all evaluated malicious submissions (0\% FNR) but incorrectly rejects 78.6\% of benign submissions.

These contrasting results illustrate a key challenge in verifying knowledge exchanged by heterogeneous SLMs. Unlike naturally generated responses, answers reconstructed from sparse top-$k$ logits may contain incomplete words, subword artifacts, or grammatical inconsistencies.
A highly lenient prompt may overlook malicious changes in the predicted meaning, whereas an overly restrictive prompt may interpret harmless reconstruction artifacts as evidence of poisoning.

Introducing more detailed constraints improves this balance.
The fixed lenient configuration reduces the FNR to 22.2\%, with an FPR of 7.4\%. Applying stricter constraints further reduces the FNR to 11.1\%, while increasing the FPR to 25.9\%. Finally, the dynamic, role- and context-rich configuration, which incorporates different possible scenarios and assigns specific roles for each, achieves an FNR of 0\% with an FPR of 33.34\%.
These findings demonstrate that prompt design and decision-boundary selection substantially influence the ability to distinguish benign reconstruction noise from malicious semantic modifications. We adopt the latter configuration because our primary security objective is to prevent poisoned submissions from entering the selective knowledge-transfer process.

\begin{table}[t]
\centering
\caption{Impact of semantic-verifier prompt design and
decision boundaries on ARC-E. FNR and FPR are evaluated
using eight public samples per round.}
\label{tab:judge_comparison}
\resizebox{\columnwidth}{!}{%
\begin{tabular}{llcc}
\toprule
\textbf{Boundary} &
\textbf{Prompt Type} &
\textbf{FNR (\%)} &
\textbf{FPR (\%)} \\
\midrule
Fixed / Highly Lenient & Simple Semantic Consistency & 87.5 & 0.0 \\
Fixed / Overly Restrictive & Simple Semantic Consistency & 0.0 & 78.60 \\
Fixed / Lenient & Minimal Constraint-Based & 22.2 & 7.4 \\
Fixed / Strict & Minimal Constraint-Based & 11.1 & 25.9 \\
Dynamic & Role- \& Context-Rich & 0.0 & 33.34 \\
\bottomrule
\end{tabular}%
}
\end{table}

\noindent\textbf{Detection Against Different Poisoning
Strategies.}
Table~\ref{tab:all-fpr-fnr} evaluates the defense against random poisoning and the proposed \sysnameatt{} across ARC-E, ARC-C, and RTE.
For random poisoning, we randomly insert malicious tokens into the transmitted top-$128$ logits, with particular emphasis on modifying the top-$1$ prediction.
Unlike \sysnameatt{}, this baseline does not explicitly optimize the poisoned logits to preserve statistical similarity to benign submissions. The detectability of random poisoning depends on the perturbation strength and the cosine similarity boundary.
Therefore, we report average detection results across multiple experiments using different poisoning strengths.

As shown in Table~\ref{tab:all-fpr-fnr}, cosine-based screening effectively detects random poisoning, achieving an FNR of approximately 0\% on ARC-E and ARC-C and 5\% on RTE. The corresponding FPRs are approximately 0\%, 5\%, and 18.5\%, respectively. These results indicate that statistical screening can effectively identify perturbations that produce noticeable deviations in client logits.

In contrast, \sysnameatt{} explicitly constrains the statistical deviation of poisoned submissions, causing cosine-based screening to fail to detect the attack on ARC-E, ARC-C, and RTE. This results in an FNR of 100\% across all three datasets. These findings demonstrate that numerical similarity alone is insufficient to detect stealthy attacks and protect the integrity of knowledge transferred through heterogeneous federated LLM distillation.

When semantic verification is incorporated, the complete \sysnamedef{} detects all evaluated \sysnameatt{} submissions, achieving an FNR of 0\% across ARC-E, ARC-C, and RTE.
The corresponding FPRs are 33.34\%, 37.04\%, and 38.10\%, respectively. These results demonstrate the benefit of examining the semantic consistency of reconstructed client predictions, particularly when malicious submissions remain statistically similar to benign knowledge and evade numerical outlier detection.

\begin{table}[t]
\centering
\caption{Detection performance of \sysnamedef{}
against random logit poisoning and \sysnameatt{}.}
\label{tab:all-fpr-fnr}
\resizebox{\columnwidth}{!}{%
\begin{tabular}{llccc}
\toprule
\textbf{Dataset} &
\textbf{Defense Type} &
\textbf{Attack Type} &
\textbf{FNR (\%)} &
\textbf{FPR (\%)} \\
\midrule
ARC-E & Cosine Similarity & Random Poisoning & $\sim$0.0 & $\sim$0.0 \\
ARC-E & Cosine Similarity & \sysnameatt{} & 100.0 & 0.0 \\
ARC-E & \sysname{} (Full) & \sysnameatt{} & 0.0 & 33.34 \\
\midrule
ARC-C & Cosine Similarity & Random Poisoning & $\sim$0.0 & $\sim$5.0 \\
ARC-C & Cosine Similarity & \sysnameatt{} & 100.0 & 0.0 \\
ARC-C & \sysname{} (Full) & \sysnameatt{} & 0.0 & 37.04 \\
\midrule
RTE & Cosine Similarity & Random Poisoning & $\sim$5.0 & $\sim$18.5 \\
RTE & \sysname{} (Step~1) & \sysnameatt{} & 100.0 & 14.29 \\
RTE & \sysname{} (Step~2) & \sysnameatt{} & 0.0 & 23.81 \\
RTE & \sysname{} (Full) & \sysnameatt{} & 0.0 & 38.10 \\
\bottomrule
\end{tabular}
}
\end{table}

\noindent\textbf{False Positives in Selective Knowledge
Distillation.}
Although the proposed defense rejects a proportion of benign submissions, the implications of these false positives differ from those in conventional aggregation-based federated learning.
In selective knowledge distillation systems such as FedMKT, not all client predictions are incorporated into the global model update. Instead, the knowledge-selection mechanism determines which client submissions contribute useful supervision for each public sample.
Thus, rejecting a benign submission does not necessarily reduce the accuracy of the global LLM or the quality of the knowledge transferred to the server, particularly if that submission would not have been selected for distillation. This distinction motivates our preference for a security-oriented semantic verification configuration that prioritizes a low FNR, even at the cost of a moderate FPR.

\begin{table}[t]
\centering
\caption{\sysnamedef{} vs. other semantic similarity systems
under \sysnameatt{} on ARC-C.}
\label{tab:sem-comparison}
\resizebox{0.85\columnwidth}{!}{%
\begin{tabular}{llccc}
\toprule
\textbf{Semantic Similarity Scheme} &
\textbf{FNR (\%)} &
\textbf{FPR (\%)} \\
\midrule
Exact Match (mean > 0.3) & 0.0  & 100.0\\
Exact Match (mean > 0.5) & 0.0  & 100.0\\
Jaccard (mean > 0.3)  & 0.0  & 55.56\\
Jaccard (mean > 0.5)  & 0.0  & 100.0\\
Jaccard (mean > 0.7)  & 0.0  & 100.0\\
\textbf{\sysnamedef{}} (Step~2) & 0.0 & \textbf{37.04} \\
\bottomrule
\end{tabular}
}%
\end{table}

We further evaluate whether simple lexical matching methods can replace the LLM-based semantic consistency check on ARC-C, a more challenging dataset. We consider exact matching and word-level Jaccard similarity between reconstructed client predictions and ground-truth answers. Each method calculates the mean score across eight public samples per client, and submissions are accepted when the mean score exceeds a predefined threshold. As shown in Table~\ref{tab:sem-comparison}, both methods can detect malicious submissions but exhibit high false positive rates. In particular, with a threshold of 0.5, both methods reject all benign submissions. These results illustrate the limitations of lexical matching when dealing with noisy reconstructed predictions on challenging reasoning tasks.
To ensure a fair comparison, we use a fixed scoring rubric for the semantic judge. However, since the judge's scores depend on the prompt and its scoring criteria, the numerical thresholds of lexical matching and LLM-based semantic verification are not directly comparable.

%% file: conclusion.tex
\section{Conclusion and Future Work}

In this paper, we investigated the vulnerability of heterogeneous federated LLM distillation to stealthy logit poisoning attacks. We introduced \sysnameatt{}, which manipulates client-submitted logits to promote attacker-selected predictions while maintaining statistical similarity to benign submissions. Our evaluation in a heterogeneous FedMKT setting demonstrated that the attack can evade cosine-based screening and degrade global model performance.

To address this threat, we proposed \sysnamedef{}, a two-stage server-side defense that combines lightweight statistical screening with LLM-based semantic consistency checking. By examining reconstructed client predictions, the defense identifies poisoned submissions that evade numerical outlier detection without requiring access to clients' private data or model parameters.
Experimental results show that \sysnamedef{} achieves final training loss close to the attack-free baseline and improves global LLM accuracy compared with cosine-only screening.

Future work will explore more adaptive poisoning strategies and improve semantic verification to reduce false positives, particularly when extending the defense to aggregation-based federated distillation schemes where preserving benign contributions may be more critical.